\documentclass[11pt,letterpaper]{article}
\usepackage[T1]{fontenc}
\usepackage{lmodern,microtype}
\usepackage[hmargin=1in,vmargin=.94in]{geometry}
\usepackage{amsmath,amssymb,amsthm,booktabs,array,tabularx,tikz,enumitem}
\usetikzlibrary{arrows.meta}
\usepackage[hidelinks]{hyperref}
\input{glyphtounicode}\pdfgentounicode=1
\hypersetup{pdftitle={The permutation model for finite missing-data tables},pdfauthor={Amir Saki and Usef Faghihi}}
\newtheorem{classification}{Theorem}
\newtheorem{lemma}{Lemma}
\newcommand{\E}{\mathbb E}\newcommand{\pr}{\mathbb P}
\newcommand{\ind}{\mathbf{1}}

\newcommand{\parity}{\operatorname{par}}
\newcommand{\obs}{\operatorname{obs}}
\newcommand{\tar}{\operatorname{tar}}
\title{\bfseries The permutation model\\for finite missing-data tables}
\author{Amir Saki \and Usef Faghihi}
\date{\small Université du Québec à Trois-Rivières, Trois-Rivières, Québec, Canada\\[2pt]
\texttt{amir.saki.math@gmail.com}\quad\texttt{usef.faghihi@uqtr.ca}}
\begin{document}
\maketitle
\begin{abstract}
Consider a survey with some missing answers. Suppose a missing-data graph can generate every positive recorded table using a positive full law. Assume that any two positive full laws with the same recorded table agree on the joint distribution of the true answers and the always-observed variables. We show that, for finite survey alphabets, the graph then generates exactly the full laws of Robins's permutation model for some fixed item order. In particular, the graph admits every positive joint distribution of the true answers and the always-observed variables. This proves the finite-table conjecture of Nabi, Bhattacharya, Shpitser, and Robins. To rule out graph structures, we construct pairs of populations that give the same recorded table but differ in the joint distribution of the survey variables. The classification allows permanently hidden variables and is formalized in Lean.
\end{abstract}

\section{Introduction}
Consider a survey with two yes-or-no questions, $A$ and $B$. Respondents may answer either question, both questions, or neither. The resulting table has nine cells, one for each pair of recorded entries from yes, no, and blank. Our aim is to recover the four probabilities for the true pair of answers.

Robins's permutation model starts with an order of the items~\cite{robins}. In the order $A,B$, the decision to record $A$ may depend on the true answer to $B$. The decision to record $B$ may depend on the recorded entry for $A$, which can be blank. Section~\ref{sec:forward} shows how to recover the full law by reversing the recording steps. We also show how reversing the assumed item order can change the recovered joint distribution even when the recorded table is fixed.

Nabi, Bhattacharya, Shpitser, and Robins asked whether the permutation model is the only missing-data graph model that allows all positive observed and target tables and identifies the target law from the observed law~\cite{reply}. The question concerns the whole family of full laws generated by a graph. A single full law can belong to permutation models for several orders.

To prove the converse, we first use the ability to generate every positive observed table to force certain connections in the graph. We then rule out connections that let two full laws agree on the observed table while differing on the target. In particular, Section~\ref{sec:two} treats two independent hidden causes that become dependent after conditioning on a shared child. This conditional dependence can prevent identification.

\section{Data, models, and the conjecture}\label{sec:setup}
Let $k\geq1$ be the number of items. For each $i$, let $X_i$ be the true value of item $i$ and let $\mathcal X_i$ be its finite alphabet. Assume that $\mathcal X_i$ has at least two elements. Let $R_i$ be one if $X_i$ is recorded and zero otherwise. The recorded value $Y_i$ is called the \emph{proxy} for $X_i$. Thus
\[
 Y_i=\begin{cases}X_i,&R_i=1,\\ ?,&R_i=0.\end{cases}
 \qquad R_i=\ind\{Y_i\ne ?\}.
\]
Here $?$ is a symbol outside $\mathcal X_i$. Let $W$ be the vector of always-observed variables. Each coordinate has a finite alphabet, and $W$ may be empty. We call the coordinates of $(W,X)$ \emph{substantive variables}. A permanently hidden variable is never observed and has no response indicator of its own.

\begin{center}\small
\begin{tabularx}{.96\linewidth}{@{}lX@{}}\toprule
Symbol & Meaning\\\midrule
$F=p(W,X,R)$ & Full law after marginalizing the permanently hidden variables.\\
$O=\obs(F)=p(W,Y)$ & Observed law. Each item contributes a value or a blank.\\
$T=\tar(F)=p(W,X)$ & Target law of the substantive variables.\\
$\mathcal M_G^+$ & Family of full laws generated by $G$ with $F(w,x,r)>0$ at every legal configuration.\\
$y_{<i},\ x_{>i}$ & Proxies before item $i$ and true values after item $i$ in the chosen order.\\\bottomrule
\end{tabularx}
\end{center}
For each proxy vector $y$, let $r_i(y)=\ind\{y_i\ne ?\}$ and write $r(y)=(r_i(y))_{i=1}^k$. Then
\[
 O(w,y)=\sum_{\{x:\,x_i=y_i\text{ whenever }r_i(y)=1\}}F(w,x,r(y)),
 \qquad T(w,x)=\sum_r F(w,x,r).
\]

\paragraph{Graph assumptions.} Let $G$ be a finite directed acyclic graph (DAG). At each stochastic vertex, a conditional distribution given its parents is called a kernel. The product of these kernels and the deterministic proxy kernels gives the joint law. A stochastic kernel may ignore any parent. The parents of $Y_i$ are exactly $X_i$ and $R_i$, and its kernel is the proxy rule above. No directed path leads from a response or proxy to a substantive or permanently hidden vertex~\cite{main}.

Hidden state spaces are unrestricted. In particular, finite hidden alphabets may have arbitrary size. Stochastic kernels may use deterministic copies. We impose strict positivity on the full law $F$ after marginalizing the hidden variables.

\paragraph{The three conditions.} Let $\Delta^+_O$ and $\Delta^+_T$ denote the sets of positive observed and target tables, respectively. The conjecture concerns the following conditions on a fixed graph.
\begin{enumerate}[label=\textup{(\roman*)},leftmargin=*,itemsep=2pt]
\item $\obs(\mathcal M_G^+)=\Delta^+_O$. Every positive observed table is possible.
\item $\tar(\mathcal M_G^+)=\Delta^+_T$. Every positive true-answer distribution is possible.
\item For all $F,F'\in\mathcal M_G^+$, if $\obs(F)=\obs(F')$, then $\tar(F)=\tar(F')$. Knowing the observed population law fixes the target law.
\end{enumerate}
In (i) and (ii), the full law used to obtain a given observed table can differ from the full law used to obtain a given target table. Condition (iii) compares only full laws that give the same observed table.

\paragraph{The permutation model.} Let $\pi$ be an order of the items and relabel the items in that order. Write $\mathcal M_\pi^+$ for the positive permutation model. Its full laws have the form
\begin{equation}\label{eq:perm}
 F(w,x,r)=p(w,x)\prod_{i=1}^k q_i(r_i\mid w,y_{<i},x_{>i}),
 \qquad y_i=\begin{cases}x_i,&r_i=1,\\ ?,&r_i=0.\end{cases}
\end{equation}
Here $p$ is any positive target law. For each $i$, the kernel $q_i$ is any positive binary conditional distribution given $w$, the earlier proxies, and the later true values.

\paragraph{Conjecture (Nabi, Bhattacharya, Shpitser, and Robins).}
Among missing-data DAG models with unrestricted observed and target laws, the permutation model is the only nonparametrically just-identified model~\cite[Sec.~1]{reply}. The finite version asks whether (i)--(iii) imply $\mathcal M_G^+=\mathcal M_\pi^+$ for some $\pi$.

\begin{classification}[Finite-table version]\label{thm:main}
Assume that $G$ satisfies the graph and alphabet assumptions above. Then (i)--(iii) hold if and only if $\mathcal M_G^+=\mathcal M_\pi^+$ for some item order $\pi$. In the necessity direction, one may take $\pi$ to be the order of the response vertices in a topological ordering after reduction to independent hidden roots.
\end{classification}
The equality is between families of full laws on $(W,X,R)$. Distinct graphs may generate the same family.

\section{How the true table is recovered in a known order}\label{sec:forward}
Suppose that $A$ and $B$ are binary, $W$ is empty, and the order is $A,B$. Equation~\eqref{eq:perm} becomes
\[
 p(a,b)\,q_A(r_A\mid b)\,q_B(r_B\mid y_A).
\]
Thus $R_A$ is independent of $A$ given $B$, and $R_B$ is independent of $(A,B)$ given $Y_A$.

\begin{center}
\begin{tabular}{lrrr@{\qquad}r}\toprule
& $Y_B=0$ & $Y_B=1$ & $Y_B=?$ & Total\\\midrule
$Y_A=0$ &12&8&20&40\\
$Y_A=1$ &6&14&20&40\\
$Y_A=?$ &8&2&10&20\\\bottomrule
\end{tabular}
\end{center}
The entries are probabilities in hundredths. In the row $Y_A=0$, the proportion of recorded $B$ values equal to one is $8/20$. Since $R_B$ is independent of $B$ given $Y_A$, the same proportion holds among all true $B$ values in that row. Thus the total mass with $Y_A=0$ and $B=1$ is $40(8/20)=16$ in the same units. Applying the calculation to every row gives
\[
 100\,p(Y_A,B)=
 \begin{pmatrix}24&16\\12&28\\16&4\end{pmatrix}.
\]
The column $B=1$ has mass $48/100$. Among the recorded $A$ values in that column, the proportion of ones is $28/(16+28)$. Since $R_A$ is independent of $A$ given $B$, this is also the proportion among all true $A$ values in that column. Therefore
\[
 \pr(A=1,B=1)=\frac{48}{100}\frac{28}{16+28}
 =\frac{84}{275}.
\]
The other cells of $p(A,B)$ follow by the same calculation.

For the order $B,A$, the same procedure starts by recovering $A$ within each column of recorded $B$. The resulting probability of $(A,B)=(1,1)$ is approximately $0.3122$, compared with $84/275\approx0.3055$ for $A,B$. Both orders reproduce the table above.

For general $k$, start at $i=k$ and work backwards. Assume that the law of $(W,Y_{\le i},X_{>i})$ is known. Let $Z_i=(W,Y_{<i},X_{>i})$. For each $x\in\mathcal X_i$, we have
\begin{equation}\label{eq:reverse}
 q_i(1\mid z)=1-\pr(Y_i=?\mid Z_i=z),\quad
 \pr(X_i=x\mid Z_i=z)=\frac{\pr(Y_i=x\mid Z_i=z)}{q_i(1\mid z)}.
\end{equation}
Indeed, $R_i$ is independent of $X_i$ given $Z_i$. The law of $(Z_i,X_i)$ follows by multiplying the recovered conditional law by $p(Z_i)$. This gives the input table for step $i-1$. At each step, positivity gives positive denominators and positive, normalized conditional laws. Each step inverts the corresponding recording operation. Thus the recovered target law and response kernels reproduce the observed table. This proves observed saturation and identifies the full law for a fixed order~\cite{robins,main}. To see target saturation, take any positive target law and record each item independently with probability $1/2$.

\section{Related work}\label{sec:related}
\paragraph{Nonresponse and saturation.}
Rubin~\cite{rubin} studied when missingness can be ignored in likelihood and Bayesian inference. Robins~\cite{robins} considered nonmonotone surveys, in which a respondent can skip one question and answer a later one. His permutation model allows recording to depend on unrecorded values. Robins and Gill~\cite{gill} studied ignorable mechanisms represented by response processes. Zhou, Little, and Kalbfleisch~\cite{zhou} developed block-conditional missing-at-random models, which process groups of variables in sequence. Nabi et al.~\cite{main} studied block-sequential, block-parallel, and permutation assumptions in a common graph framework.

\paragraph{Other ways to identify a saturated model.}
Sadinle and Reiter~\cite{icin} showed that itemwise conditionally independent nonresponse can identify a saturated model. For each item, they impose independence of its true value and response indicator given the other true values and indicators. These simultaneous restrictions differ from the unrestricted parent kernels used here. They also studied sequential restrictions for groups of variables and their relation to group permutation models~\cite{seq}. Tchetgen Tchetgen, Wang, and Sun~\cite{choice} studied discrete-choice models for response patterns. In Chen's pattern graphs~\cite{chen}, the vertices are entire recording patterns. The conjecture here concerns directed acyclic graphs on the survey variables, response indicators, proxies, and hidden variables.

\paragraph{Identification and observable restrictions in graphs.}
Mohan, Pearl, and Tian~\cite{mpt} used graphs to study which distributions can be recovered from incomplete data. Mohan and Pearl~\cite{test,review} studied the corresponding testable implications. Shpitser, Mohan, and Pearl~\cite{smp} connected missing-data recovery to causal identification. Tian~\cite{tian} gave algorithms for recovering joint and marginal laws. Bhattacharya et al.~\cite{bnsr} developed a procedure covering more general missingness structures. Guo and Nabi~\cite{mtree} proposed a tree-based procedure for identifying weighting steps in conditional DAGs. These works ask what can be recovered in a specified model. Our classification also requires that the graph generate every positive observed table.

\paragraph{Why existing completeness results do not settle this question.}
Nabi, Bhattacharya, and Shpitser~\cite{full} gave graphical completeness results for full-law recovery, including graphs with hidden variables. Full-law identification implies target identification by summing over the responses. The converse can fail. Two full laws may give the same observed table and differ in their response probabilities while agreeing on the target law~\cite[online supplement]{main}. Nabi and Bhattacharya~\cite{fit} studied testable restrictions of missing-data models. Guo, Zhao, and Nabi~\cite{cross} studied the criss-cross structure, where recording each item may depend on the other item's true value. Additional assumptions can give identification in that structure. Tikka and Karvanen~\cite{rank} gave rank conditions for recovery in categorical colluder models. Condition (iii) is imposed on all positive laws, including laws at which these ranks may fail.

\paragraph{The converse question.}
Nabi et al.~\cite{reply} posed the converse question in their response to discussants. The proof below uses the known self-censoring and criss-cross obstructions. The reduction of hidden networks is related to latent projection~\cite{evans}. We use observed saturation to force specific graph connections. We then use explicit pairs of laws to show which connections violate target identification.

\section{Reducing to a pair of questions}\label{sec:reduce}
A \emph{source} is a permanently hidden root. Its draw is independent of the draws at all other roots. For now, assume that every hidden vertex is a source. Section~\ref{sec:finish} reduces arbitrary hidden networks to this case. Fix a topological order of the vertices, so each parent precedes its children. Order the items by their response vertices. Thus, when $A$ is the earlier item of a pair, $R_A$ precedes $R_B$.

\paragraph{Removing one-valued coordinates.}
Let $G'$ be the induced graph obtained by deleting the always-observed vertices with singleton alphabets. In each remaining kernel, substitute the unique value of each deleted parent. Conversely, a kernel on $G'$ extends to $G$ by ignoring the deleted parents. The deleted kernels contribute factors of one. Thus the full laws correspond bijectively, and the observed and target laws correspond by the same deletion. In particular, positivity and conditions (i)--(iii) are preserved. The substitution applies both before and after the reduction to independent roots. In what follows, all graph statements refer to the graph with these vertices removed.

\paragraph{Why the deletion is necessary.}
Let $X$ be a binary item and let $H$ be a hidden root independent of $X$. Assume that $H$ parents $R$, and that $X,H$ parent an always-observed vertex $W$ with alphabet $\{w_0\}$. Give the proxy its usual parents. The hidden component meeting $R$ contains $W$. Its substantive boundary, defined in Section~\ref{sec:own}, therefore contains $X$ through $X\to W$. Since the factor for $W$ is one, every full law has the form
\[
  F(w_0,x,r)=p_X(x)\sum_h p_H(h)p_R(r\mid h)=p_X(x)p_R(r).
\]
Every positive product of this form is attainable. For a positive observed table $(o_0,o_1,o_?)$, take $p_R(1)=o_0+o_1$ and $p_X(x)=o_x/(o_0+o_1)$. This proves observed saturation and identifies the target. Taking $p_R(1)=1/2$ shows that any positive target is attainable. Thus the original graph satisfies (i)--(iii), but it violates the conclusion of Lemma~\ref{lem:own}. Deleting $W$ removes the boundary containing $X$.

\begin{lemma}[Fixing other items]\label{lem:reduce}
Assume (i). Choose two substantive variables. Keep the hidden roots, the chosen variables, and the responses and proxies of any chosen items. Then the induced graph generates every observed law on the chosen pair when its kernels may have zero entries.
\end{lemma}
\begin{proof}
Extend the given pair table by fixing every other substantive variable at a chosen value and recording every other item. Let $O_0$ be this extended table. For $0<\epsilon<1$, let $O_\epsilon=(1-\epsilon)O_0+\epsilon U$, where $U$ is the uniform observed table. Condition (i) gives a representation of each $O_\epsilon$.

Let $N$ be the number of full cells on $(W,X,R)$. Fix the kernels and the laws of all sources except one. For each state $h$ of the remaining source, let $v(h)$ be the full probability vector obtained by fixing that source at $h$. The original full law is $\int v(h)\,dp(h)$.

This integral belongs to the convex hull of the range of $v$. To see this, separation first puts the integral in the closed convex hull. The relative interior of the closed convex hull lies in the convex hull. If the integral lies on the relative boundary, take a supporting hyperplane through it. The range lies on one side of the hyperplane, so $v(h)$ lies on the hyperplane almost surely. Repeat the argument in the resulting lower-dimensional affine space. Since the probability vectors lie in an affine space of dimension at most $N-1$, Carath\'eodory's theorem gives a representation using at most $N$ states. Apply this argument to each source in turn. Each replacement preserves the full law. See Rosset, Gisin, and Wolfe~\cite{card} for related bounds.

With at most $N$ states per source, we can put all parameters in a fixed finite product of closed probability simplices. The observed cells are polynomial functions of these parameters. By compactness, a convergent subsequence of parameters as $\epsilon\downarrow0$ gives a representation of $O_0$.

In that representation, the omitted variables have their prescribed values almost surely. For an omitted item, its recorded value fixes both its true value and its response. Substitute the constants in the kernels of their children in topological order. This gives the same law on the remaining variables and preserves the independence of the sources.
\end{proof}

\paragraph{Extending a witness to a complete survey.}
The examples below use one or two designated items and, in some cases, a vector $C$ of other substantive vertices along a path. Let $D$ contain the designated true vertices and the path vertices. Let $J$ be the set of designated item indices. Use the specified binary kernels on the selected roots, on $D$, and at the designated responses. Each other substantive vertex $s$ ignores its parents and draws from a fixed positive law $u_s$. Each other response is an independent fair coin. This includes the responses of items along the path. Keep all proxy rules.

For each $s\in D$, let $b_s$ map its alphabet onto $\{0,1\}$. Choose weights $l_s(t)>0$ that sum to one within each group of labels with a common bit. In a binary kernel $k_s$, replace the output bit by the exact label $t$ with probability $k_s(b_s(t)\mid\text{parent bits})l_s(t)$. A response that reads an exact label uses its bit and treats a blank as a separate input. Let $G_e$ be the joint law of the bits in $D$ and the designated responses in population $e$. Multiplying the kernels and summing over the hidden roots gives
\begin{equation}\label{eq:extension}
 F_e(v,r)=G_e(b_D(v),r_J)
 \prod_{s\in D}l_s(v_s)\prod_{s\notin D}u_s(v_s)\,2^{-(k-|J|)} .
\end{equation}
Here $v=(w,x)$ and $b_D(v)=(b_s(v_s))_{s\in D}$. Thus positivity of $G_e$ implies positivity of $F_e$.

For observed equality, compare the joint law of all path bits $C$ and the designated binary proxies. Given these values, draw each revealed exact label from its group weights. Mask each path item by its independent response coin. Draw the remaining variables and responses as specified above. This gives the exact survey record by the same conditional law in both populations. Therefore equality of the binary records, jointly with $C$, gives equality of the full observed tables. Any target event in the bits in $D$ is an event in the full substantive alphabet. A difference in its probability is therefore preserved.

\begin{lemma}[Connections between true variables]\label{lem:adj}
Assume (i). Any two distinct substantive vertices are joined by a directed arrow or have a common source parent.
\end{lemma}
\begin{proof}
Use Lemma~\ref{lem:reduce} with a dependent pair whose values are always recorded. If there is no direct arrow or common source, the two substantive kernels read disjoint sets of independent sources. Thus their outputs are independent, contrary to the chosen law.
\end{proof}

\section{Which substantive values can a hidden source reveal?}\label{sec:own}
Form an undirected graph with the sources and their substantive children as vertices. Join each source to each of its substantive children. A source with no substantive child is an isolated vertex. Let $D$ be a connected component of this graph. Write $K(D)$ for the substantive vertices in $D$ together with their substantive parents. We call $K(D)$ the substantive boundary of $D$. Say that $D$ \emph{touches} $R_i$ if a source in $D$ parents $R_i$.

For example, let $U,V$ be independent sources with a common substantive child $C$. Conditioning on $C$ may make $U,V$ dependent. If $S$ is a substantive parent of $C$, their conditional law may also depend on $S$.

\begin{lemma}[Conditional source laws]\label{lem:post}
Given the substantive values, the source vectors of distinct components are independent. For each $D$, the conditional law of its sources depends on the substantive values only through $K(D)$.
\end{lemma}
\begin{proof}
Let $s=(w,x)$ and let $h_D$ denote the source values in $D$. Each substantive kernel with source parents uses sources in a single component, since its parents share a child. Group the product of the source laws and substantive kernels as $g_0(s)\prod_D g_D(h_D,s_{K(D)})$. Each factor $g_D$ includes the source laws in $D$. Given $s$, the normalizing sum over the sources factors by component, and the common factor $g_0(s)$ cancels. The same argument uses integrals for general roots.
\end{proof}

\begin{lemma}[An item cannot reveal its own value to its response]\label{lem:own}
Under (iii), $X_i\to R_i$ is absent. Moreover $X_i\notin K(D)$ for every component $D$ touching $R_i$.
\end{lemma}
\begin{proof}
Let $J$ be a true bit and let $R$ indicate whether it is recorded. Consider two populations with the following probabilities for $J$ and $R$.
\[
\begin{array}{c|ccc}
&\pr(J=1)&\pr(R=1\mid J=1)&\pr(R=1\mid J=0)\\\hline
 I&3/5&1/2&1/2\\
 II&7/10&3/7&2/3
\end{array}
\]
In both populations the recorded masses of one and zero are $3/10$ and $1/5$, respectively. Thus the observed laws agree, although the prevalences differ. If $X_i\to R_i$ is present, take $J$ to be the bit of $X_i$ and use the extension in \eqref{eq:extension}. This contradicts (iii).

Now suppose $A=X_i$ belongs to $K(D)$. Let $H_0$ be a source in $D$ that parents $R_i$, and let $J$ be its bit. Take a shortest path from $H_0$ to a substantive vertex that is either $A$ or a child of $A$. For bits $u,v$, let $u\oplus v$ denote addition modulo two. At each intermediate substantive vertex, output the sum modulo two of its two path roots. If the path ends at $A$, copy the last root into $A$. If it ends at a child of $A$, draw $A$ as a fresh fair bit. At that child, output the sum of $A$ and the last root. In this second case $A$ does not appear earlier on the path, since the path is shortest.

In either case write the successive bits as $H_0=J,H_1,\ldots,H_\ell=A$. The bits after $J$ are independent and fair. For each $j=1,\ldots,\ell$, let $C_j=H_{j-1}\oplus H_j$. Let $\parity(C)$ be the sum of the $C_j$ modulo two, with empty sum zero. Then
\begin{equation}\label{eq:xor}
 A=J\oplus\parity(C).
\end{equation}
For fixed $J$, the map from $(H_1,\ldots,H_\ell)$ to $C$ is a bijection. Hence $C$ is uniform and independent of $J$. This includes the case $\ell=0$, when $A=J$.

For each population $e$, let $m_e(j,r)$ be the joint mass of $J=j$ and $R_i=r$ given by the table above. The source $H_0$ supplies the prevalence of $J$, and $R_i$ reads $H_0$ to apply the response probabilities. The bijection gives
\[
 G_e(a,c,r)=2^{-\ell}m_e\bigl(a\oplus\parity(c),r\bigr).
\]
Each full cell is positive because each $m_e(j,r)$ is positive. For fixed $c$, the recorded cell with bit $a$ has mass $2^{-\ell}m_e(a\oplus\parity(c),1)$. The blank cell has mass $2^{-\ell}/2$ in both populations. Thus the joint law of $C$ and the proxy is the same. However, the target event $A\oplus\parity(C)=1$ has probability $3/5$ in one population and $7/10$ in the other. By \eqref{eq:extension}, this contradicts (iii).
\end{proof}

\begin{lemma}[Direction of the substantive arrows]\label{lem:direction}
Assume (i) and (iii). If $D$ touches $R_i$, every substantive child of a source in $D$ is a direct parent of $X_i$.
\end{lemma}
\begin{proof}
Let $C$ be a substantive child of a source in $D$. By Lemma~\ref{lem:own}, $C\ne X_i$. An arrow $X_i\to C$ would put $X_i$ in $K(D)$. A source shared by $X_i$ and $C$ would belong to $D$ through $C$, so it would also put $X_i$ in $K(D)$. Thus Lemma~\ref{lem:adj} gives $C\to X_i$.
\end{proof}

\section{A hidden component shared by two recording decisions}\label{sec:two}
\begin{lemma}[Inputs required by pair saturation]\label{lem:inputs}
Assume (i) and (iii). Let $A,B$ be items in response order. Then $B\to R_A$ is present or $B$ and $R_A$ have a common source. Also, at least one of the following holds: $A\to R_B$, $Y_A\to R_B$, or $A$ and $R_B$ have a common source. A source shared by $B$ and $R_A$ forces $B\to A$. A source shared by $A$ and $R_B$ forces $A\to B$.
\end{lemma}
\begin{proof}
By Lemma~\ref{lem:reduce}, we may choose an observed pair table in which $B$ is always recorded and the response rate for $A$ varies with $B$. Neither $R_B$ nor $Y_B$ can parent $R_A$ by the response order. Lemma~\ref{lem:own} excludes $A$ as an input. If $B$ is neither a parent of $R_A$ nor a child of any of its source parents, $R_A$ is independent of $B$ in this reduced graph. This contradicts the chosen table.

Similarly, choose a table in which $A$ is always recorded and the response rate for $B$ varies with $A$. Then $R_A$ is constant. If none of the three stated inputs is available, the source parents of $R_B$ parent neither $A$ nor $B$, and $R_B$ is independent of $A$. Finally, Lemma~\ref{lem:direction} gives the two forced arrows. Acyclicity excludes their simultaneous presence.
\end{proof}

\begin{lemma}[Separate source components]\label{lem:two}
Assume (i) and (iii). No source component touches two distinct responses.
\end{lemma}
\begin{proof}
Suppose that a component touches $R_A$ and $R_B$, in that order. Choose a simple path between source parents $H_0$ of $R_A$ and $H_m$ of $R_B$. Let $C_1,\ldots,C_m$ be the substantive vertices along the path. Each $C_j$ parents both $A$ and $B$ by Lemma~\ref{lem:direction}. A shared source gives $m=0$.

\begin{center}
\begin{tikzpicture}[>=Stealth, xs/.style={font=\normalsize},every node/.style={xs}]
\node (u) at (0,1) {$H_0$}; \node (v) at (3,1) {$H_1$};
\node (c) at (1.5,0) {$C_1$}; \node (a) at (-1.1,0) {$R_A$}; \node (b) at (4.1,0) {$R_B$};
\foreach \s/\t in {u/c,v/c,u/a,v/b} \draw[->] (\s) -- (\t);
\end{tikzpicture}\\[-2pt]
{\small The source connections when $m=1$. Other inputs to the responses are omitted.}
\end{center}

\emph{Step 1. The conditional law of the endpoint signs.}
Let $H_0,\ldots,H_m$ be independent fair signs in $\{-1,+1\}$. For each $j$, use the following kernel at $C_j$.
\[
 \pr(C_j=c\mid H_{j-1}=u,H_j=v)=(1+cuv/2)/2.
\]
Thus $C_j$ reports the product $H_{j-1}H_j$ correctly with probability $3/4$. The products are independent fair signs and are independent of $H_0$. Indeed, $H_0$ and the products determine all the root signs bijectively. Given $C=c$, the endpoint signs have mean zero, and the $j$th product has mean $c_j/2$. The product--observation pairs are independent. The internal root signs cancel when the successive products are multiplied. Thus
\[
 e(c)=\E[H_0H_m\mid C=c]=2^{-m}\prod_{j=1}^m c_j .
\]
For $m=0$ this says $\E[H_0^2]=1$.

\emph{Step 2. The true pair laws.}
Index the two populations by $\sigma\in\{-1,+1\}$. For fixed $c$, let $d=e(c)/16$. Given $C=c$, choose $(A,B)$ independently of the path roots with law
\[
 T_\sigma(a,b\mid c)=1/4-\sigma d(-1)^{a+b},\qquad a,b\in\{0,1\}.
\]
The two marginals are fair, and all cells are positive. The table below gives the local kernels that realize this law.

\emph{Step 3. The response kernels.}
Record $A$ with probability $1/2+H_0(-1)^b/4$. When $R_A=1$, record $B$ with probability $1/2+\sigma H_m(-1)^a/4$. If $R_B$ can read true $A$, use that same probability when $R_A=0$. If $R_B$ reads $Y_A$, use probability $1/2$ when $Y_A=?$.

Lemma~\ref{lem:inputs} gives the inputs needed for these kernels. An item bit may be supplied by a common source instead of by the item itself. Let $Q$ be the source used in such a case, or a source shared by $A,B$ when their true values have no direct arrow. In both cases $Q$ lies outside the path component, since that component contains neither $A$ nor $B$ by Lemma~\ref{lem:own}. Write $T=T_\sigma(\cdot,\cdot\mid c)$. The following rows give the assignments. The second substantive draw reads all $C_j$, which are parents of both $A$ and $B$.
\begin{center}\small
\begin{tabularx}{\linewidth}{@{}lX@{}}\toprule
Response inputs and true-pair connection & Substantive kernels\\\midrule
Direct inputs, $A\to B$ & Draw $A$ fair. Draw $B=b$ with probability $2T(A,b)$.\\
Direct inputs, $B\to A$ & Draw $B$ fair. Draw $A=a$ with probability $2T(a,B)$.\\
Direct inputs, common source $Q$ & Copy a fair $Q$ into $A$. Draw $B=b$ with probability $2T(Q,b)$.\\
$R_A$ reads $B$ through $Q$ & Copy a fair $Q$ into $B$. Using $B\to A$, draw $A=a$ with probability $2T(a,B)$. Use $Q$ at $R_A$.\\
$R_B$ reads $A$ through $Q$ & Copy a fair $Q$ into $A$. Using $A\to B$, draw $B=b$ with probability $2T(A,b)$. Use $Q$ at $R_B$.\\\bottomrule
\end{tabularx}
\end{center}
Here a direct input at $R_B$ may be the proxy $Y_A$. Lemma~\ref{lem:inputs} rules out the need for two source substitutions. The rows are normalized since both marginals of $T$ are fair. Given $C=c$, the pair $(A,B)$ has law $T_\sigma(\cdot,\cdot\mid c)$ for every compatible assignment of the path roots. Thus conditioning on $(C,A,B)$ gives the same law of the path roots as conditioning on $C$ alone.

\emph{Step 4. The observed and target tables.}
When both items are recorded, multiply the two response probabilities. Given $C=c,A=a,B=b$, the terms linear in an endpoint sign have mean zero. The product term has mean $\sigma(-1)^{a+b}e(c)/16$. Thus the complete cell given $C=c$ has probability
\begin{equation}\label{eq:cancel}
 \left[1/4-\sigma d(-1)^{a+b}\right]
 \left[1/4+\sigma d(-1)^{a+b}\right]=1/16-d^2 .
\end{equation}
Each recorded $A$ row totals $1/4$, since $A$ is fair and its mean response probability is $1/2$. If $R_B$ reads true $A$, each recorded $B$ column also totals $1/4$. If $R_B$ reads $Y_A$, each cell $(?,b)$ has mass $1/8$. Indeed, $\pr(R_A=0,B=b\mid C=c)=1/4$, and $B$ is recorded with probability $1/2$ on this event. Subtract the complete-cell masses from the row or column totals to obtain the remaining single-blank cells. Subtract the total mass of the complete and single-blank cells from one to obtain the double blank. Hence the two populations have the same observed table given $C=c$.

Each $c$ has probability $2^{-m}$. For any fixed $c$, the two probabilities of $\{C=c,A=B=1\}$ differ by $2^{1-m}|d|>0$. This is a target event even when the corresponding path items are partly missing. The path kernels, true pair cells, and response probabilities are all positive. Equation~\eqref{eq:extension} therefore gives two positive full laws contradicting (iii).
\end{proof}

\paragraph{Example with one common child.}
Let $m=1$ and let $R_B$ read $Y_A$. Given either sign of $C_1$, the observed table is
\[
 \begin{array}{c|rrr}
 1024\,\pr(Y_A,Y_B\mid C_1)&0&1&?\\\hline
 0&63&63&130\\1&63&63&130\\?&128&128&256
 \end{array}.
\]
For $C_1=+1$, the true cell $(1,1)$ has mass $7/32$ in one population and $9/32$ in the other. The corresponding probabilities that both items are recorded, conditional on this cell and $C_1$, are $9/32$ and $7/32$. Thus the observed complete cell has mass $63/1024$ in both populations.

\section{What the later response can learn about an earlier item}\label{sec:early}
Let $A$ precede $B$ in response order. We first show that $R_B$ needs an input that tells it whether $A$ was recorded. We then exclude an arrow from $A$ to $R_B$, a common source, and access to $A$ through a longer path in a source component.

\begin{lemma}[The earlier proxy is necessary]\label{lem:proxy}
Assume (i) and (iii). For each pair $A,B$ in response order, $Y_A\to R_B$ is present. Moreover, $A\to R_B$ is absent, and $A,R_B$ have no common source.
\end{lemma}
\begin{proof}
Consider the graph reduced to $A,B$ by Lemma~\ref{lem:reduce}. Deletion can only shrink the source components and their boundaries. By Lemma~\ref{lem:own}, any component touching $R_A$ has boundary contained in $\{B\}$. Any component touching $R_B$ has boundary contained in $\{A\}$. By Lemma~\ref{lem:two}, the two sets of components are disjoint. If neither $R_A$ nor $Y_A$ parents $R_B$, we may integrate the two sets of sources separately given $(A,B)$, by Lemma~\ref{lem:post}. Thus every full law has the form
\[
 p(a,b)\,p(r_A\mid b)\,p(r_B\mid a).
\]
Let $s,t$ be the alphabet sizes of $A,B$. Construct an observed table with mass one in each complete cell, $t$ in each cell $(a,?)$, $s$ in each cell $(?,b)$, and $2st$ in the double blank, all divided by $5st$. In the factorization above, let $\beta_a=p(R_B=1\mid a)$. The complete mass in row $a$ is $\beta_a\sum_b p(a,b)p(R_A=1\mid b)$. Its $B$-blank mass is $(1-\beta_a)$ times the same sum. These two positive masses are equal, so $\beta_a=1/2$. The same calculation by columns gives $p(R_A=1\mid b)=1/2$ for each $b$. These rates give equal total masses for the complete cases and the double blank. Our table gives them masses $1/5$ and $2/5$, respectively. This contradicts pair saturation. Thus $R_B$ reads the recording status of $A$ through $R_A$ or $Y_A$.

Suppose that $R_B$ can also read true $A$ by an arrow or a common source. We use the criss-cross obstruction~\cite{main,fit,cross}. Let $p_{ab}=\pr(A=a,B=b)$. Let $\alpha_b$ be the response probability for $A$ at $B=b$, and let $\beta_a$ be the response probability for $B$ at $A=a$ when $R_A=0$. When $R_A=1$, use response probability $1/2$ for $B$ in both populations.
\[
\begin{array}{c|c|c|c}
 &100\,(p_{00},p_{01},p_{10},p_{11})
 &(\alpha_0,\alpha_1)&(\beta_0,\beta_1)\\ \hline
 I &(40,10,10,40)&(1/2,1/2)&(1/2,1/2)\\
 II&(44,9,11,36)&(5/11,5/9)&(25/72,25/36)
\end{array}
\]
In both populations the masses of the four true cells with $R_A=1$ are $(1/5,1/20,1/20,1/5)$ in row order. Half of each mass also records $B$. For each $b$, the mass of the observed cell $(?,b)$ is $\sum_a p_{ab}(1-\alpha_b)\beta_a$. It equals $1/8$ in both populations. Thus the common observed table is
\begin{equation}\label{eq:cross}
 p(Y_A,Y_B)=
 \begin{pmatrix}1/10&1/40&1/8\\1/40&1/10&1/8\\1/8&1/8&1/4\end{pmatrix},
 \qquad \text{row and column order }0,1,?.
\end{equation}
The target probability $\pr(A=1,B=1)$ is $0.40$ in population I and $0.36$ in population II.

To realize these laws, use either true-pair arrow to draw the second item conditional on the first. If the items have only a common source, copy a source bit with the required marginal into one item and let the other item read that bit. By Lemma~\ref{lem:inputs}, $R_A$ can read $B$ directly or through a source. If a response uses a source for the other item's bit, copy the source into that item. The forced true-pair arrow then permits the required conditional draw of the second item. At most one response needs a source in place of a direct input. If $Y_A$ supplies the recording status, $R_B$ tests whether it is blank.

The four true cells and both outcomes of each response have positive probabilities under these kernels. By \eqref{eq:extension}, the common observed table and the target difference persist on the full graph. This contradicts (iii). Consequently $R_B$ cannot read true $A$ by an arrow or a common source. Lemma~\ref{lem:inputs} now gives the arrow $Y_A\to R_B$.
\end{proof}

\begin{lemma}[Earlier values on a hidden path]\label{lem:earlier}
Assume (i) and (iii). If $R_A$ precedes $R_B$ and $D$ touches $R_B$, then $A\notin K(D)$.
\end{lemma}
\begin{proof}
Suppose $A\in K(D)$. Start at a root with bit $J$ that parents $R_B$. Apply the path construction of Lemma~\ref{lem:own} to reach $A$ or a child of $A$. This gives $A=J\oplus\parity(C)$, where $C$ is uniform and independent of $J$. Each coordinate of $C$ is distinct from $A,B$ and parents $B$ by Lemma~\ref{lem:direction}.

We show that $B$ can read the bit $J$. If $A$ is a child of a source in $D$, then $A$ also parents $B$ by Lemma~\ref{lem:direction}. Thus $B$ can recover $J$ from $A$ and $C$. Otherwise the path ends at a child $C_{\mathrm{end}}$ of $A$, and $A\to C_{\mathrm{end}}\to B$. Lemma~\ref{lem:adj} then gives $A\to B$ or a common source for $A,B$, since $B\to A$ would form a cycle. In the common-source case, use that source as the fair endpoint bit and copy it into $A$. The source lies outside $D$ because $B\notin K(D)$ by Lemma~\ref{lem:own}. Thus $B$ can recover $J$ in either case. Also, $A$ is an ancestor of $B$. A common source for $B,R_A$ would force $B\to A$ by Lemma~\ref{lem:inputs}, so $B\to R_A$ is present.

Use the two laws of Lemma~\ref{lem:proxy} with $J$ in place of the first true bit. Give $J$ its listed marginal and draw $B$ conditional on the reconstructed $J$. Let $R_A$ use the rates $\alpha_b$. Let $R_B$ use $J$ and the recording status given by $Y_A$ to apply the second response rule. Then $C$ is independent of $(J,B,R_A,R_B)$. Given $C=c$, interchange the recorded labels of $J$ if $\parity(c)=1$ and leave blanks fixed. This transforms \eqref{eq:cross} into the observed table of $(Y_A,Y_B)$. Thus both populations have the same joint law of $C$ and the two proxies. However, the target probability
\[
 \pr\{A\oplus\parity(C)=1,\ B=1\}=\pr(J=1,B=1)
\]
is $0.40$ in population I and $0.36$ in population II. Each active full cell is the product of the positive mass of $C=c$ and the corresponding positive crossed full cell with first bit $a\oplus\parity(c)$. Therefore \eqref{eq:extension} gives a contradiction to (iii).
\end{proof}

\section{From the graph lemmas to model equality}\label{sec:finish}
\begin{proof}[Proof of Theorem~\ref{thm:main}]
First assume that every hidden vertex is a source and that (i) and (iii) hold. By Lemmas~\ref{lem:own} and~\ref{lem:proxy}, $R_i$ receives no direct input from its own true value or an earlier true value. By the response order it receives no later response or proxy. An earlier response is a function of its proxy. Let $D$ be a component touching $R_i$. By Lemmas~\ref{lem:own} and~\ref{lem:earlier}, $K(D)$ contains only always-observed variables and true values of later items.

Fix $(w,x)$ and a response pattern $r$. The proxy rule determines the proxy arguments of every response kernel. Let $h_i$ be the source vector in the components touching $R_i$, and let $k_i$ be the original response kernel. By Lemmas~\ref{lem:two} and~\ref{lem:post}, these vectors are disjoint and conditionally independent given $(w,x)$. Their respective conditional laws depend only on $(w,x_{>i})$. Thus
\[
 p(r\mid w,x)=\prod_{i=1}^k
 \int k_i(r_i\mid w,x_{>i},y_{<i},h_i)
       \,dP(h_i\mid w,x_{>i}).
\]
For each $i$, the integral is a normalized binary kernel. To check positivity, extend any legal arguments $(w,x_{>i},y_{<i},r_i)$ to a full configuration $(w,x,r)$. A zero integral would give a zero full cell at this configuration. Hence $\mathcal M_G^+\subseteq\mathcal M_\pi^+$.

Conversely, let $F\in\mathcal M_\pi^+$. By (i) there is $F'\in\mathcal M_G^+$ with $\obs(F')=\obs(F)$. The inclusion just proved puts $F'$ in $\mathcal M_\pi^+$. The reconstruction in \eqref{eq:reverse} gives $F'=F$. Thus the two families are equal. Section~\ref{sec:forward} shows that every permutation model satisfies (i)--(iii).

\paragraph{Reduction of hidden vertices to sources.}
Now let the hidden vertices have arbitrary parents allowed by the graph assumptions. For each retained cell $(w,x,r)$, fix the proxies by their defining rule. The product of the substantive and response kernels at these values is a function of the hidden values. Integrating this product against the hidden kernels in topological order gives the retained cell probability.

Process the hidden vertices in topological order. Assume that the earlier hidden outputs have been represented by finite random tables. There are finitely many cases to consider, one for each retained cell and each sequence of earlier table choices. For a case $j$, let $b_j(z)$ be the retained cell weight obtained by fixing the current hidden output at $z$ and integrating over the later hidden kernels.

Fix a parent configuration $c$ of the current hidden vertex that occurs in one of these cases. Consider the vector of the functions $b_j$ for the cases with configuration $c$. These functions are measurable and bounded. Apply the barycenter argument in Lemma~\ref{lem:reduce} to this vector under the hidden kernel at $c$. It gives a finite distribution on output values with the same integral in each case. Do this for every reached configuration $c$. Draw an entry independently for each such configuration and store the entries in one random table. The hidden vertex returns the entry for its configuration. It can use a fixed value for unreached configurations. This replacement preserves every retained cell probability. Repeat at each hidden vertex. The result has one independent finite random table per hidden vertex.

To define the projected graph, make each original hidden vertex a root. Let a retained vertex receive input from any vertex that reaches it along a directed path with only hidden internal vertices. For a hidden input, use its independent random table. Successive substitution of the hidden functions gives each retained kernel in terms of its projected inputs.

For the reverse direction, take finite sources and kernels on the projected graph. In the original graph, let each hidden vertex store its own independent draw and pass along the source and retained values it receives through hidden paths. Each stored tuple has a finite alphabet. Each retained child can read the inputs required by its projected kernel. Thus the original graph realizes the same retained law. The bound in Lemma~\ref{lem:reduce} allows the projected source alphabets to be taken finite. Both directions preserve the proxy kernels. See also Evans's latent-projection result~\cite[Theorem~4.13]{evans}. We may therefore apply the independent-root argument to the projected graph. Restoring the constant coordinates completes the proof.
\end{proof}

\section{Scope}
The necessity proof uses observed saturation and target identification. Once the graph and permutation model generate the same full laws, the graph also generates every positive target table. The Lean code is available on Zenodo~\cite{lean-supplement}. The Lean theorem \texttt{ArbitraryKernels.\allowbreak full\_classification} starts with the kernels of the original DAG and proves equality with a positive permutation family from these two hypotheses. The formal proof includes the reduction of measurable hidden kernels to finite sources, both directions of the graph reduction, and deletion of constant always-observed variables. For $N$ retained cells, the Lean proof uses the ambient-dimension bound $N+1$ on the number of states at each projected source.

The boundary tables in Lemma~\ref{lem:reduce} are used to test observed saturation. The pairs of laws that violate identification are strictly positive on the retained cells. Some use deterministic copying at hidden configurations, as allowed by the graph assumptions. Imposing positivity before marginalization or bounding hidden alphabet sizes changes the class of laws under study. The compactness argument also uses finite substantive alphabets. The extension to continuous positive densities remains open here.

\section*{Use of generative AI}

Under the authors' direction and supervision, OpenAI's ChatGPT was used
in parts of the development and verification of the arguments and in the
preparation of this manuscript. The authors take responsibility for the
contents of the manuscript.

\end{document}